\documentclass[twocolumn,floatfix,superscriptaddress,amsmath,amsfonts,amssymb,aps]{revtex4-2}
\usepackage{graphicx}% Include figure files
\usepackage{dcolumn}% Align table columns on decimal point
\usepackage{bm}% bold math
\usepackage{color}
\usepackage{amssymb}
\usepackage{amstext}
\usepackage{amsbsy}
\usepackage{float}

\begin{document}

\preprint{APS/123-QED}

\title{Spin-Controlled Excitonic Resonances Originating from Excitations of the Localized Tb 5d$^1$ Electrons in the AFM Kondo-Lattice Metal Tb$_2$PdSi$_3$}

\author{N. N. Kovaleva}
\email{kovalevann@lebedev.ru}
\affiliation{P.N. Lebedev Physical Institute, Russian Academy of Sciences, Leninsky prospect 53, 119991 Moscow, Russia}
\date{\today}% It is always \today, today,

\begin{abstract}
To explore the non-Fermi-liquid behavior in a quasi-hexagonal AFM Kondo-lattice metal Tb$_2$PdSi$_3$ (with $T_{\rm N}$\,=\,23.6\,K), we use wide-band 350-{\mbox 48\,000}\,cm$^{-1}$\,(0.04-6.0\,eV) spectroscopic ellipsometry at temperatures 10\,$\leqslant$\,T\,$\leqslant$\,250\,K. The measured spectra of complex (pseudo)dielectric function $\tilde\varepsilon(\omega)$\,=\,$\varepsilon_1(\omega)+{\rm i}\varepsilon_2(\omega)$ and optical conductivity $\sigma_1(\omega)$ of a high-quality Tb$_2$PdSi$_3$ single crystal show slight anisotropy between [100] and [001] directions and weak temperature dependence. However, the examined difference spectra, $\Delta\sigma_1(\omega)$($T$,10\,K) ($T$\,=\,30,\,40,\,and\,75\,K), indicate that significant anisotropic changes in the optical spectral weight (SW) occur across the $T_{\rm N}$ in the wide spectral range below $\sim$25\,000\,cm$^{-1}$\,($\sim$3.0\,eV), incorporating in addition to the Drude resonance the mid-infrared optical bands at $\sim$0.2, $\sim$0.6\,eV, and $\sim$1.0\,eV, which originate from  excitations of the localized Tb 5d$^1$ electrons. From the comprehensive temperature study of the peak positions, widths, and oscillator strengths of the $\sim$0.2 and $\sim$0.6\,eV bands, we find that they exhibit anomalous broadening below the $T_{\rm N}$. This indicates that the  $\sim$0.2 and $\sim$0.6\,eV optical bands can be associated with the spin-controlled excitonic resonances. Moreover, we discover that the optical SW changes $\Delta {\rm SW}$(75\,K,10\,K), expressed in terms of the kinetic energy increase $\Delta K$(75\,K,10\,K)\,$\sim$\,0.0042\,eV, indicate that the localization of Tb 5d$^1$ electrons sets on at $\sim$50\,K, possibly leading to the non-Fermi-liquid behavior.\end{abstract}

\pacs{Valid PACS appear here}% PACS, the Physics and Astronomy

\maketitle

\section{\label{sec:level1}INTRODUCTION}
A growing number of publications reports a non-Fermi-liquid behavior observed in many materials families ranging from high-temperature superconductors (HTSCs) including cuprates and pnictides to heavy fermion metals. The non-Fermi-liquid behavior is characterized by a linear (or nearly-linear) resistivity dependence at finite temperatures when approaching the low-temperature antiferromagnetic (AFM) transition, in contrast to a quadratic dependence caused by inelastic electron-electron scattering  peculiar for metals and Fermi-liquids \cite{Abrikosov}. 

Many ternary Pd-based rare-earth ($R$\,=\,Eu,\,Gd,\,Tb,\,Dy,\,Ho,\,Er) silicide compounds in the form of $R_2$PdSi$_3$ display a linear resistivity behavior while approaching AFM transition temperatures \cite{Szitula,Malik,Frontzek}. These compounds originate from $R$Si$_2$ compounds, which have a layered structure similar to the AlB$_2$-type ($P6/mmm$) crystal structure and exhibit quasi-hexagonal symmetry \cite{Graw}. In particular, Tb$_2$PdSi$_3$, exhibits a nearly-linear resistivity dependence in [100] polarization below $\sim$100\,K while approaching the AFM transition at $T_{\rm N}$\,=\,23.6\,K \cite{Majumdar}. In addition, Tb$_2$PdSi$_3$ reveals an anomalous broad peak in the magnetic susceptibility near $T^*$\,$\sim$\,55\,K \cite{Bonner} and anisotropic ``spin-glass''-like behavior at low temperatures ($T \leq$ 10\,K) \cite{Frontzek,Paulose,Frontzek_1,Frontzek_2}. 
In Tb$_2$PdSi$_3$, the Fermi level states are associated with the intrinsic 5d$^1$ electrons, while the 4f Tb states responsible for a large magnetic moment of 9.68 $\mu_B$ 
are localized at 8 eV below the $E_{\rm F}$ \cite{Chaika}.\\

In our previous spectroscopic ellipsometry study of high-quality Tb$_2$PdSi$_3$ crystals \cite{Kovaleva_SciRep_2012}, it was found that significant changes in the optical conductivity $\sigma_1(\omega)$ occur across the $T_{\rm N}$\,=\,23.6\,K in 
the spectral range below $\sim$1\,eV, incorporating, in addition to the Drude resonance, the mid-infrared (MIR) optical bands at $\sim$0.2 and $\sim$0.6\,eV. The evidence of the magnetically-controlled behavior of the MIR optical bands was related to the intersite  $d^1d^1 \rightleftharpoons d^2d^0$  Mott-Hubbard-type electronic excitations \cite{TanabeSugano}. Here, using the spectroscopic ellipsometry approach, we present a comprehensive investigation of the temperature dependence of the MIR optical bands at $\sim$0.2 and $\sim$0.6\,eV across the AFM ordering transition temperature at $T_{\rm N}$\,=\,23.6\,K in a high-quality Tb$_2$PdSi$_3$ single crystal, following their peak positions $\omega_j$, full widths at half maximum (FWHM) $\gamma_j$, as well as oscillator strengths $S_j$. It was discovered that these MIR bands demonstrate critical shifts of their maxima positions and anomalous broadening below the $T_{\rm N}$. An intrinsic broadening of the bandwidth is predicted for a Mott-Hubbard (MH) exciton within the extended Hubbard model influenced by the presence of AFM spin order \cite{Fisher,Brinkman,Nagaoka,Nagaoka1}. Then, our results give key evidence that the $\sim$0.2 and $\sim$0.6\,eV MIR optical bands in a Kondo-lattice metal Tb$_2$PdSi$_3$ can be associated with the spin-controlled excitonic resonances. Moreover, we discover that the
%optical SW changes $\Delta {\rm SW}$(75\,K,10\,K) expressed in terms of the kinetic energy %increase $\Delta K$(75\,K,10\,K)\,$\sim$\,0.0042\,eV indicate that the 
localization of Tb 5d$^1$ electrons sets in at $\sim$50\,K, which possibly leads to the %formation of localized Tb 5d$^1$ electronic states and the 
associated non-Fermi-liquid behavior in Tb$_2$PdSi$_3$.

\section{\label{sec:level1}SPECTROSCOPIC ELLIPSOMETRY STUDY OF Tb$_2$PdSi$_3$ SINGLE CRYSTALS}
\subsection{\label{sec:level2_1}Crystal growth of Tb$_2$PdSi$_3$ single crystals (possible defects)}
The Tb$_2$PdSi$_3$ single crystals were grown from high-purity materials controlling oxygen impurities. The polycrystalline feed rods were synthesized from bulk pieces of the constituent materials (Tb, Pd, and Si) of high purity 99.9\% or higher. The starting materials were initially arc-melted in a water-cooled Cu crucible in Ar to obtain overall homogeneity. The high-quality Tb$_2$PdSi$_3$ single crystals were grown by the floating-zone (FZ) technique from polycrystalline feed rods under optical heating near melting temperatures of 1500\,$^{\circ}$C. To improve the crystal structure, the thermal treatment was finally undertaken. The crystallographic orientation of the grown Tb$_2$PdSi$_3$ single crystals was verified by X-ray diffraction method \cite{Graw,Behr}. 

The ordering of the Pd and Si honeycomb layers in AlB$_2$-derived structure results in a hexagonal superstructure $2a\times2b\times8c$. Partial statistical mixing of Pd and Si creates anti-site defects, similar as in the layered triple compounds GeBi$_2$Te$_4$ \cite{Shelimova,Karpinsky_1997} and AFM topological insulator MnBi$_2$Te$_4$ \cite{Kovaleva_JCP,Kovaleva_MatLet,Kovaleva_APL_2024}, which leads to disruption of the the long-range superstructure. Faults in the $8c$ superstructure periodicity depends on the stacking sequence of shifted PdSi$_3$ honeycomb layers, leading also to stacking disorder along the $c$ axis. In addition, deviation from the exact 2:1:3 stoichiometry, resulting from Si evaporation during FZ crystal growth, introduce vacancies in the Pd-Si hexagonal layers. In turn, the Pd and Si anti-site defects and vacancies cause local strain and can modify the local crystal electric field of Tb$^{3+}$ ions. This can lead to a random anisotropy component which locally pins magnetic moment and resists coherent long-range alignment. In the present study we investigated two samples further noted as Sample\,1 and Sample\,2 in the text. Relying on the obtained in the present study results, we conclude that Sample 2 seemingly possesses better single-crystalline quality and more perfect long-range AFM  structure. 

\subsection{\label{sec:level2_2}Spectroscopic ellipsometry approach for the Tb$_2$PdSi$_3$ single crystals}
Two samples were cut from grown single-crystal ingots of Tb$_2$PdSi$_3$, with the hexagonal [001] optical axis (OA) positioned in the sample plane. The samples were polished to a standard optical grade. The spectroscopic ellipsometry approach \cite{Azzam,Roseler} was applied in the present experiments. This optical technique provides substantial advantages over usual reflection technique as follows: (i) it is self-normalizing, since there is no need for additional reference measurements, and (ii) the real $\varepsilon_1(\omega)$ and imaginary $\varepsilon_2(\omega)$ parts of the complex dielectric function $\tilde\varepsilon(\omega)$\,=\,$\varepsilon_1(\omega)+{\rm i}\varepsilon_2(\omega)$, as well as the real part of optical conductivity, $\sigma_1(\omega)$, can be obtained in a straightforward way without the Kramers-Kronig transformation. For a particular angle of incidence $\phi$, the raw experimental data are represented by real values of ellipsometric angles, $\Psi$ and $\Delta$, for any wavenumber. These values are defined through the complex Fresnel reflection coefficients for light parallel (r$_{\rm p}$) and perpendicular (r$_{\rm s}$) to the plane of incidence 
\begin{eqnarray}
{\rm tan} \Psi {\rm e}^{i\Delta} = {\rm r_p}/{\rm r_s}. 
\label{eq1}
\end{eqnarray}
In particular, for a hexagonal (uniaxial) crystal the anisotropic Fresnel inversion should be used for a uniaxial case, with the estimated error for the used approximation \cite{Jellison,Humlicek}. 
The [100]- and [001]-axis complex pseudodielectric functions (PDFs) of the two samples (Sample\,1 and Sample\,2) were investigated in a wide spectral range using a set of ellipsometers at Max-Planck-Institut für Festk\"{o}rperforschung, Stuttgart. Independent measurements were carried out for each of the [100] and [001] principal axes lying in the plane of incidence. The VIS-UV measurements were conducted with a rotating analyzer-type home-built ellipsometer (for more details, see Refs.\,\cite{Kircher,Vina}). Another home-build ellipsometer in combination with a Bruker IFS 66vis/s FTIR spectrometer was used for midinfrared (MIR) measurements as described in Refs.\,\cite{Henn,Bernhard}. The temperature-dependent measurements were carried out in a wide-temperature range from 10 to 250\,K in He-flow cryostats evacuated to a base pressure of $\sim$2$\times$10$^{-9}$\,Torr. For the temperature measurements, the sample was mounted on a cold finger of the He-flow cryostats. The MIR and VIS-UV ellipsometry measurements were performed for an angle of incidence $\phi$\,=\,70$^\circ$. The data were taken in the 350-9000\,cm$^{-1}$ range with a spectral resolution of 4\,cm$^{-1}$ and in the 4000-48\,000\,cm$^{-1}$ range with a spectral resolution of 0.05\,eV. For the experiments in the MIR range free-standing wire-grid polarizers were used. The prism-retarder that introduces a phase shift between the p- and s- components of the light allowed to determine the ellipsometric angles $\Delta$ unambiguously in the range of 360$^\circ$. An appropriate calibration procedure was performed to correct the shortcomings of the optical components \cite{Roseler}. The ellipsometric angles $\Psi$ and $\Delta$ were calculated from the measured optical signals as described elsewhere \cite{Roseler}. The tensor components of the complex PDF, specified by the angle of the light incident on the sample $\phi$ and the preset polarizer angle, were derived using a standard numerical procedure \cite{Azzam,Roseler}.

If a uniaxial material is oriented such that its OA lies in the plane of incidence parallel to the sample surface, the cross-polarization terms in the dielectric tensor become zero. In this configuration, standard ellipsometric technique can be used to measure the material's PDF, which because of the uniaxial anisotropy will be dependent on the angle of incidence 
$\phi$ \cite{Aspnes}. However, it was demonstrated that for this particular case \cite{Jellison} the anisotropy correction does not result in a really good approximation of the measured PDF to actual complex dielectric function for the ``ordinary'' and ``extraordinary'' rays. 

Meanwhile, we would like to note that in the present study we are mainly focused on the temperature effects in the $\sigma_1(\omega)$ spectra associated with the short-range and long-range AFM spin-spin correlations between the neighboring Tb magnetic moments around the $T_{\rm N}$. As it was shown in our earlier spectroscopic elliposmetry study of a detwinned AFM LaMnO$_3$ single crystal, supported by the theoretical analysis, the spin-spin correlations effects are much more pronounced in the high-spin (HS) and low-spin (LS) excitations around the $T_{\rm N}$ than the orbital effects specified by the orbital angle \cite{Kovaleva_LMO_PRB,Kovaleva_LMO_PRL}. Therefore, we consider that the magnetically anisotropic HS and LS excitations occurring around the $T_{\rm N}$\,=\,23.6\,K in AFM Tb$_2$PdSi$_3$ crystal can be traced from the temperature-dependent PDF measured for [100] and [001] directions in the plane of incidence. Moreover, since the dependence on the angle of incidence enters through the orbital angle, the magnetically anisotropic effects should not be notably affected by the angle of incidence, which also validates the associated difference in the optical conductivity spectra $\Delta\sigma_1(\omega,\Delta T)$.

\begin{figure*}
\centering
\includegraphics[width=16.0cm]{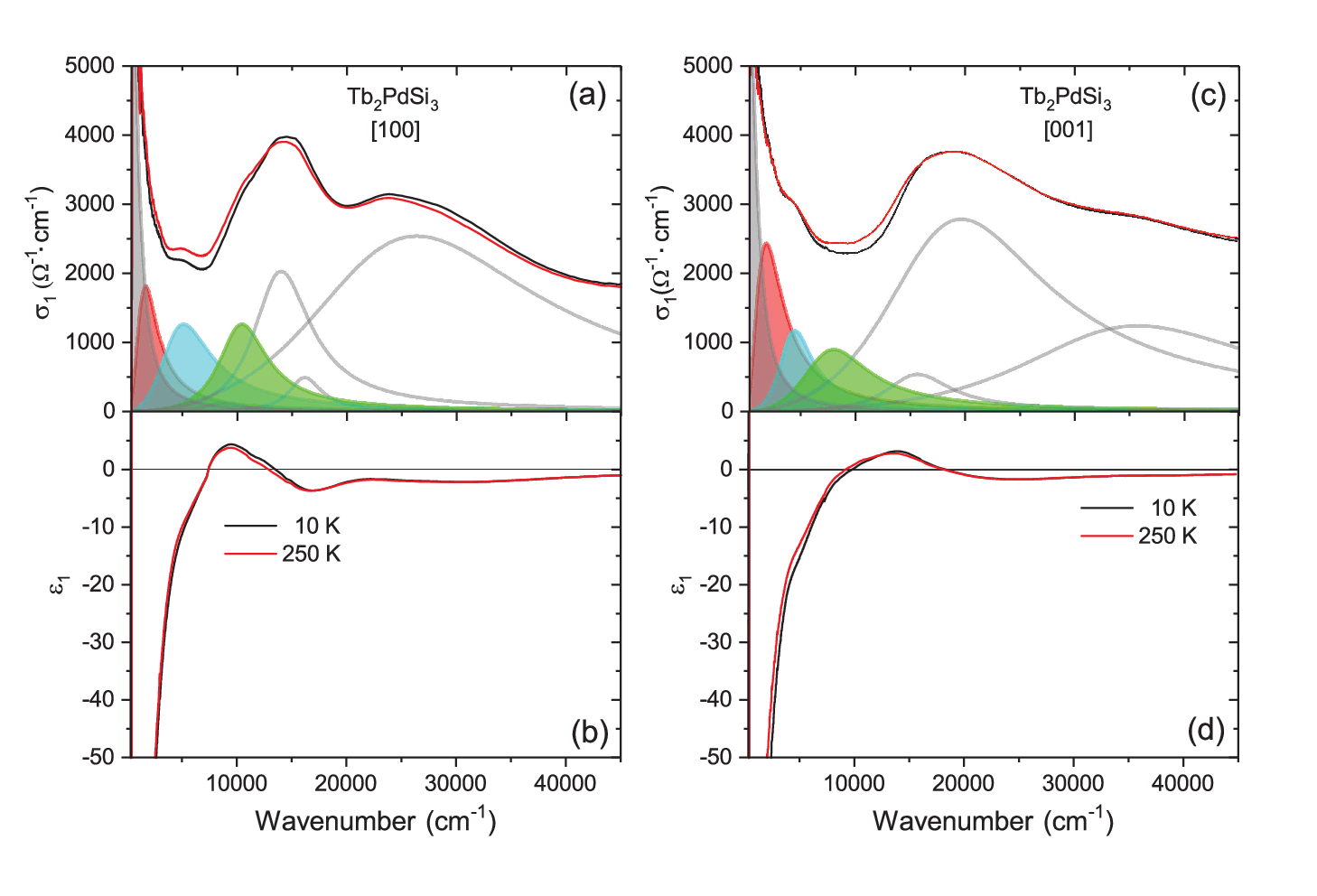}
\caption{Wide-band low-temperature ($T$=10\,K) and high-temperature ($T$=250\,K) spectra (shown by solid black and red curves, respectively), of (a,c) $\langle\sigma_1(\omega)\rangle$ and (b,d) $\langle\varepsilon_1(\omega)\rangle$, measured at the angle of incidence of 70$^\circ$ for the two high-symmetry directions [100] and [001] lying in the plane of incidence, related to the complex (pseudo)dielectric function $\langle\tilde\varepsilon(\omega)\rangle$. The Drude resonance (represented by gray shaded area) and Lorentz bands resulting from the classical dispersion analysis (Eq.\,(\ref{eq2})) of the presented spectra at $T$=10\,K are displayed (low-energy Lorentz bands represented by red, blue, and green shaded area are listed as $\omega_1$, $\omega_2$, and $\omega_3$, respectively, in Tables\,\ref{tbl1} and \ref{tbl2}.)}
\label{Fig1}
\end{figure*}

Fig.\,~\ref{Fig1} displays the in-plane [100] and out-of-plane [001] wide-band low-$T$ (10\,K) and high-$T$ (250\,K) (a,c) optical conductivity $\langle\sigma_1(\omega)\rangle$ and (b,d) the real part $\langle\varepsilon_1(\omega)\rangle$ of the complex PDF $\langle\tilde\varepsilon(\omega)\rangle$, measured at the angle of incidence of 70$^\circ$ for the two high-symmetry directions lying in the sample surface parallel to the plane of incidence. As can be seen, the presented optical spectra display slight anisotropy on the whole investigated 350-48\,000\,cm$^{-1}$ spectral range and weak changes in the measured 10-250\,K temperature range. We would like to note that the $\varepsilon_2(\omega)$ and $\varepsilon_1(\omega)$ of hexagonal ErSi$_2$ films (grown with the in-plane orientation), obtained from near-normal reflectance measurements within the same spectral range at 
$T$\,=\,300\,K \cite{Guizzetti} are in a reasonably good agreement with the relevant [100] spectra of $\langle\varepsilon_2(\omega)\rangle$ and $\langle\varepsilon_1(\omega)\rangle$ shown for Tb$_2$PdSi$_3$ at $T$\,=\,250\,K in Fig.\,~\ref{Fig1}(a,b). Indeed, in the near-normal-incidence reflection measurements, the electric field vector lies primarily in the plane of the sample surface, and the influence of the perpendicular (``ordinary'') component is minimized, thus the measurement effectively determines the ``extraordinary'' component.       
                
In the $\langle\sigma_1(\omega)\rangle$ spectra shown in Fig.\,~\ref{Fig1}(a,c) one can clearly see the main spectral features characterizing the [100]- and [001]-axis response, respectively, of the high-quality Tb$_2$PdSi$_3$ single crystal. Here, the low-frequency spectra are dominated by a metallic-like Drude contribution, and at higher frequencies interband optical transitions emerge, which can be identified by the resonance in $\varepsilon_2(\omega)$ and the corresponding antiresonance in $\varepsilon_1(\omega)$ appeared at the same frequency and obeying the Kramers-Kronig relations.  
To separate different contributions in the investigated optical spectra, the classical Drude-Lorentz (DL) dispersion analysis (Eq.\,~(\ref{eq2})) was carried out, which allows one to present the complex dielectric function $\tilde\varepsilon(\omega)$ in terms of the zero-frequency Drude resonance accounting for the free charge carrier contribution and a sum of Lorentz oscillators responsible for the interband transitions 
\begin{eqnarray}
\tilde\varepsilon(\omega)=\epsilon_{\infty}-\frac{\omega_{pl}^2}{\omega^2+{\rm i}\omega \gamma_D}+\sum_j \frac{S_j \omega_j^2}{\omega_j^2-\omega^2-{\rm i}\omega \gamma_j}.
\label{eq2}
\end{eqnarray}
Here, the plasma frequency $\omega_{pl}$ and scattering rate $\gamma_D$ characterize the Drude contribution, the parameters $\omega_j$, $\gamma_j$, and $S_j$ correspond to the maximum, full width at half maximum (FWHM), and dimensionless oscillator strength of the individual $j$th Lorentz oscillator, respectively, and $\epsilon_{\infty}$ is the dielectric function core contribution. Lorentz oscillators are routinely used to parameterize broad interband absorption, see, for example 
Refs. \cite{Kovaleva_LMO_PRB,Kovaleva_PRB_YTO,Kovaleva_JAC,Abadizaman}. The temperature-dependent spectra $\langle\sigma_1(\omega,T)\rangle$ and $\langle\varepsilon_1(\omega,T)\rangle$ are well described in terms of the DL model (Eq.\,~(\ref{eq2})) in the whole investigated frequency range. As an illustration, the contributions from the Drude and Lorentz bands to the $\underline{\langle}\langle\sigma_1(\omega)\rangle\rangle$ at $T$=10\,K in the [100]- and [001]-axis spectra are demonstrated in Fig.\,\ref{Fig1}(a,c), respectively. According to the results of the applied dispersion analysis, the low-frequency spectra are dominated by the contributions from the Drude resonance and two MIR bands peaking at $\omega_1$ and $\omega_2$ in the [100]- and [001]-axis response. In addition, the pronounced optical band shows up there at $\omega_3$, followed by the strong higher-energy interband transitions (for more details, see Tables\,~\ref{tbl1} and \ref{tbl2}).

In our earlier spectroscopic ellipsometry study \cite{Kovaleva_SciRep_2012} we have investigated detailed temperature changes in the $\langle\sigma_1(\omega)\rangle$ spectra associated with the higher-frequency interband optical transitions at intermediate temperatures between 10 and 250\,K. It was shown that in the [100]- and [001]-axis spectra the higher-frequency optical bands broaden at elevated temperatures, while their intensities decrease. The major temperature changes occur between 100 and 250\,K and, therefore, can be related to the ordinary lattice anharmonicity effects \cite{Kittel}. In the present spectroscopic ellipsometry study, we intended to resolve relatively weak temperature changes in the $\sigma_1(\omega)$ spectra of Tb$_2$PdSi$_3$ single crystal associated with the redistribution of optical spectral weight, SW($\omega_c$)\,=\,$\int_0^{\omega_c} \sigma_1(\omega')d\omega'$, in the proximity to the AFM transition at $T_{\rm N}$\,=\,23.6\,K, as well as induced by the precursor effects near and around the $T^*$\,$\sim$\,55\,K.
\begin{table}
\centering
\caption{Parameters $\omega_j$, $\gamma_j$, $S_j$, and $N_{eff}$ of Loretzians' peak positions, FWHM, dimensionless oscillator strength, and effective number of electronic charge carriers, respectively, obtained from the dispersion analysis (Eq.(\ref{eq2})) of the complex dielectric function in the [100]-axis response of Tb$_2$PdSi$_3$ single crystal (Sample\,1) at $T$\,=\,10\,K ($\varepsilon_{\infty}$\,=\,0.82). The corresponding Drude parameters are $\omega_{\rm pl}$\,=\,21840\,cm$^{-1}$ (2.71\,eV) and $\gamma_D$\,=\,668\,cm$^{-1}$ (0.083\,eV).}
\begin{tabular}[c]{@{}c@{~~}c@{~~}c@{~~}c@{~~}c@{~~}c@{~~}c@{~~}c@{~~}c@{~~}c@{~~}c@{~~}}
\hline
&  \quad$\omega_j$,\,{\rm cm}$^{-1}$\,(eV)~&\quad $\gamma_j$,\,{\rm cm}$^{-1}$\,(eV)~&\quad $S_j$~&\quad $N_{eff}$\\ \hline
$\omega_1$ & \quad 1625\,(0.20) & \quad 2415\,(0.30) & \quad 99.6 & \quad 0.171 \\
$\omega_2$ & \quad 5100\,(0.63) & \quad 5670\,(0.70) & \quad 16.5 & \quad 0.278 \\ 
           & \quad 8600\,(1.07) & \quad 4140\,(0.51) & \quad 0.40 & \quad 0.020 \\
$\omega_3$ & \quad 10\,420\,(1.30)& \quad 5355\,(0.66) & \quad 3.73 & \quad 0.263 \\
           & \quad 13\,990\,(1.74)& \quad 6350\,(0.79) & \quad 3.94 &       \\ 
           & \quad 16\,152\,(2.00)& \quad 3590\,(0.45) & \quad 0.40 &       \\
           & \quad 23\,330\,(2.89)& \quad 4227\,(0.52) & \quad 0.04 &       \\
           & \quad 26\,345\,(3.27)& \quad 26\,230\,(3.25)& \quad 5.75&       \\ \hline
\end{tabular}
\label{tbl1}       % Give a unique label
\end{table}
\begin{table}
\centering
\caption{Parameters $\omega_j$, $\gamma_j$, $S_j$, and $N_{eff}$ of Loretzians' peak positions, FWHM, dimensionless oscillator strength, and effective number of electronic charge carriers, respectively, obtained from the dispersion analysis (Eq.(\ref{eq2})) of the complex dielectric function in the [001]-axis response of a Tb$_2$PdSi$_3$ single crystal (Sample\,1) at $T$\,=\,10\,K ($\varepsilon_{\infty}$\,=\,0.13). The corresponding Drude parameters are $\omega_{\rm pl}$\,=\,20710\,cm$^{-1}$ (2.57\,eV) and $\gamma_D$\,=\,847\,cm$^{-1}$ (0.105\,eV). }
\begin{tabular}[c]{@{}c@{~~}c@{~~}c@{~~}c@{~~}c@{~~}c@{~~}c@{~~}c@{~~}c@{~~}c@{~~}c@{~~}}
\hline
&  \quad$\omega_j$,\,{\rm cm}$^{-1}$\,(eV)~&\quad $\gamma_j$,\,{\rm cm}$^{-1}$\,(eV)~&\quad $S_j$~&\quad $N_{eff}$\\ \hline
$\omega_1$ & \quad 1883\,(0.23) & \quad 3250\,(0.40) & \quad 133.9 & \quad 0.308 \\
$\omega_2$ & \quad 4485\,(0.56) & \quad 3739\,(0.46) & \quad 13.0  & \quad 0.170 \\ 
$\omega_3$ & \quad 8037\,(0.99) & \quad 7459\,(0.93) & \quad 6.2   & \quad 0.26 \\
           & \quad 15\,679\,(1.95)& \quad 7175\,(0.89) & \quad 0.94  & \quad 0.15 \\
           & \quad 19\,678\,(2.44)& \quad 18\,673\,(2.32) & \quad 8.0  &       \\ 
           & \quad 35\,766\,(4.43)& \quad 27\,660\,(3.43) & \quad 1.6  &       \\ \hline
\end{tabular}
\label{tbl2}       % Give a unique label
\end{table}

\begin{figure*}
\centering
\includegraphics[width=16.0cm]{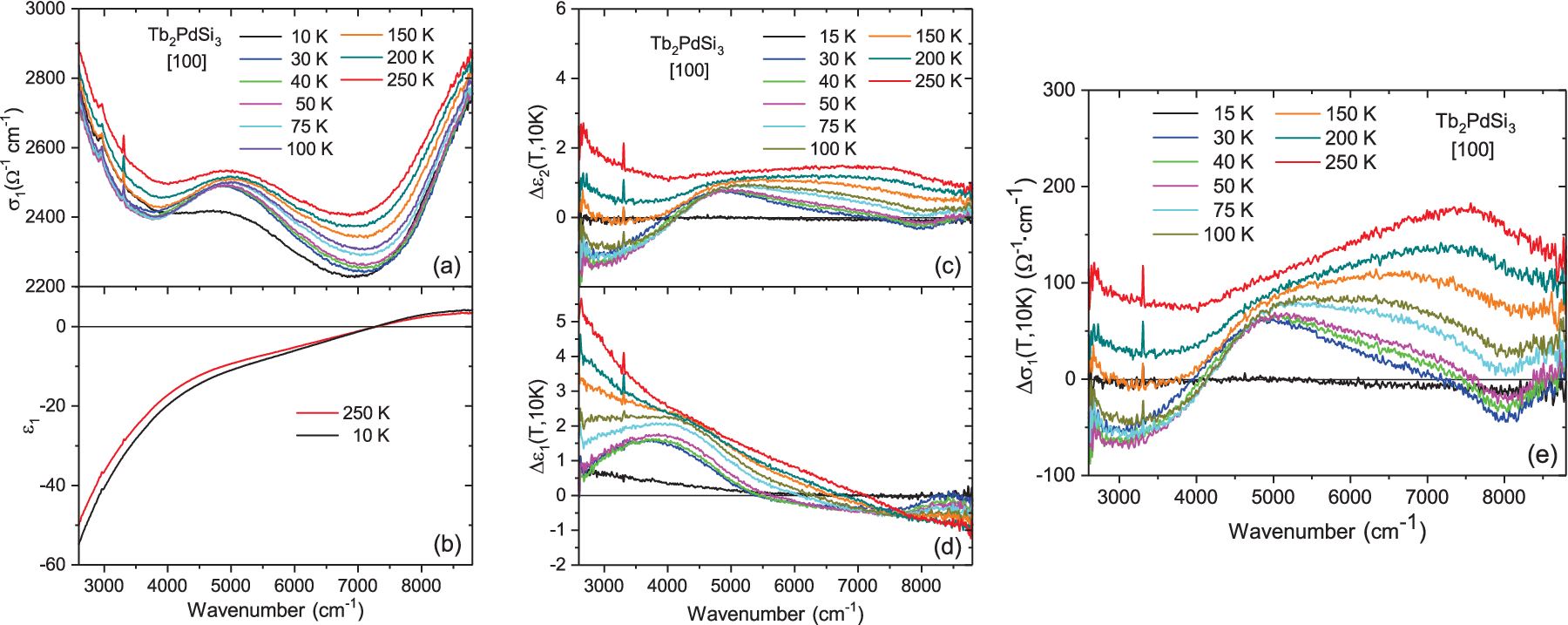}
\caption{Temperature dependence of (a) $\langle\sigma_1(\omega)\rangle$ and (b) $\langle\varepsilon_1(\omega)\rangle$ for the band peaking at $\omega_2$ measured at angle of incidence of 70$^{\circ}$ in [100] geometry for the temperatures ranging from 10 to 250\,K (Sample\,2). Temperature variation of the corresponding difference spectra of (c) $\Delta\varepsilon_2$($T$,10\,K)\,=\,$\varepsilon_2(\omega,T)-\varepsilon_2(\omega,10\,{\rm K})$ and (d) $\Delta\varepsilon_1$($T$,10\,K)\,=\,$\varepsilon_1(\omega,T)-\varepsilon_1(\omega,10\,{\rm K})$ of the imaginary and real parts of the complex (pseudo)dielectric function, respectively, and (e) of the optical conductivity, $\Delta\sigma_1$($T$,10\,K)\,=\,$\sigma_1(\omega,T)-\sigma_1(\omega,10\,{\rm K})$.}
\label{Fig2}
\end{figure*}

The wide-range (10-250\,K) temperature dependence of the $\langle\sigma_1(\omega)\rangle$ for the band peaking at $\omega_2$ is presented in Fig.\,~\ref{Fig2}(a), meanwhile, as can be seen from Fig.\,~\ref{Fig2}(b), the corresponding changes in the real part of the $\langle\varepsilon_1(\omega)\rangle$ are almost negligible within the investigated temperature range. The temperature dependence of the difference spectra, 
$\Delta\varepsilon_2(\omega)$($T$,10\,K) and $\Delta\sigma_1(\omega)$($T$,10\,K), indicates the existence of two distinct temperature regimes (see Figs.\,~\ref{Fig2}(c,e)). The first one corresponds to relatively low temperatures around the $T_{\rm N}$, where the $\omega_2$ optical band displays narrowing as the temperature increases. Such anomalous behavior cannot be described by the lattice anharmonicity mechanism, which typically leads to the broadening of optical bands as the temperature rises above the Debye temperature ($\sim$\,100\,K) accompanied by a decrease in their intensity, while the band optical SW is conserved. The difference spectra shown in Fig.\,~\ref{Fig2}(c,e) indicate that the second temperature regime corresponds to higher temperatures (50\,K $\leq T \leq$ 100\,K) and can be associated with the transfer of optical SW to the 5000–8000 cm$^{-1}$ spectral range. Correspondingly, in the $\Delta\varepsilon_1(\omega)$($T$,10\,K) difference spectra shown in Figs.\,~\ref{Fig2}(d), a shift of the isosbestic point from 5200 cm$^{-1}$ toward higher wavenumbers near 7500 cm$^{-1}$ is observed thus confirming the optical SW transfer with increasing temperature.

\begin{figure*}
\centering
\includegraphics[width=16.0cm]{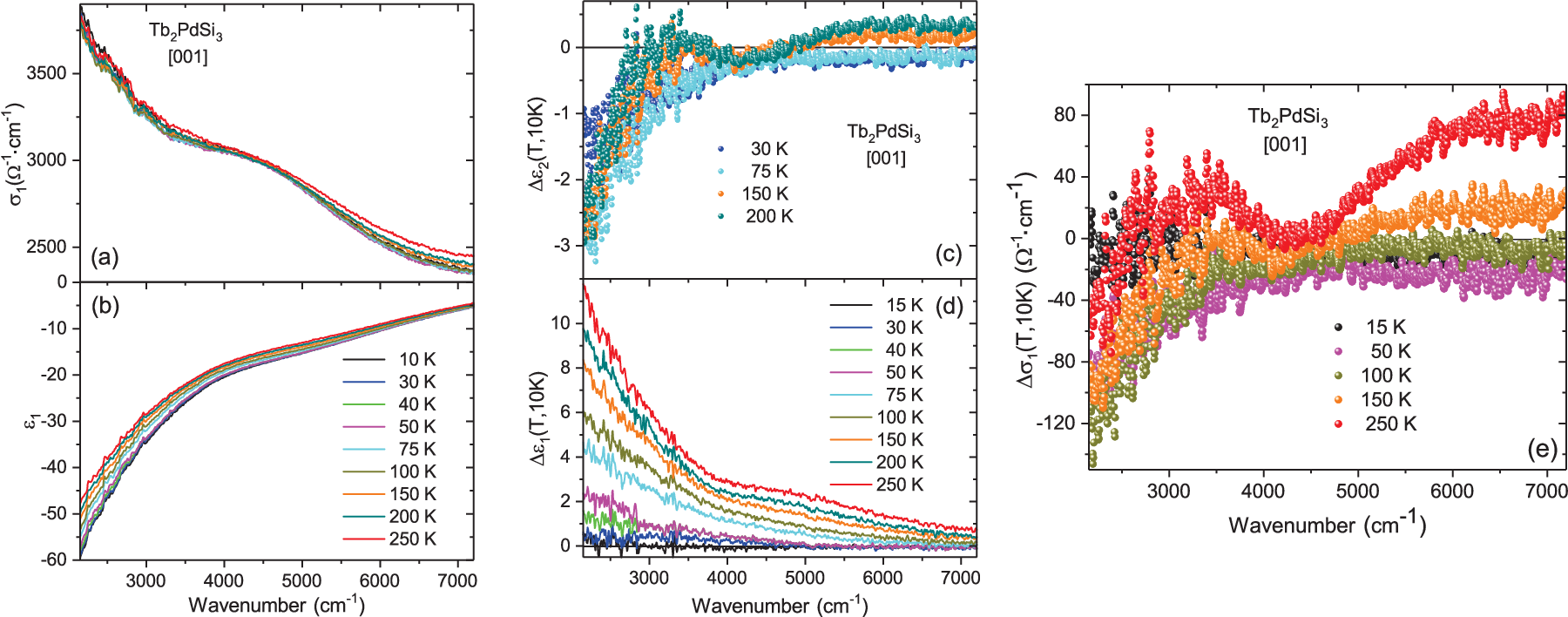}
\caption{Temperature dependence of (a) $\langle\sigma_1(\omega)\rangle$ and (b) $\langle\varepsilon_1(\omega)\rangle$ for the band peaking at $\omega_2$ measured at an angle of incidence of 70$^{\circ}$ in [001] geometry for the temperatures ranging from 10 to 250\,K (Sample\,2). Temperature variation of the corresponding difference spectra (c) $\Delta\varepsilon_2$($T$,10\,K)\,=\,$\varepsilon_2(\omega,T)-\varepsilon_2(\omega,10\,{\rm K})$ and (d) $\Delta\varepsilon_1$($T$,10\,K)\,=\,$\varepsilon_1(\omega,T)-\varepsilon_1(\omega,10\,{\rm K})$ of the imaginary and real parts of the (pseudo)dielectric function, respectively, and (e) of the optical conductivity, $\Delta\sigma_1$({\it T},10\,K)\,=\,$\sigma_1(\omega,T)-\sigma_1(\omega,10\,{\rm K})$.}
\label{Fig3}
\end{figure*}

In contrast to the [100] response, the band at $\omega_2$ exhibits relatively weak temperature dependence in the [001] response over a broad temperature range of 
10–250\,K (see Fig.\,~\ref{Fig3}(a)). This dependence is almost indistinguishable against the noisy background. However, the temperature dependence of the $\langle\varepsilon_1(\omega)\rangle$ allows a fairly reliable observation of the corresponding temperature effects (see Fig.\,~\ref{Fig3}(b)). These changes can also be identified in the difference spectra, $\Delta\varepsilon_1(\omega)$($T,10\,K$) and $\Delta\sigma_1(\omega)$($T$,10\,K) (see Fig.\,~\ref{Fig3}(d,e)). Unlike the [100] spectra, the changes occurring at low temperatures in the [001] spectra, seemingly, primarily correspond to the most significant changes in the $\omega_1$ band. Against the background of these changes, variations in the $\omega_2$ band appear to be practically imperceptible (see Fig.\,~\ref{Fig3}(c,e)). Nevertheless, these changes become noticeable at higher temperatures (100\,K $\leq T \leq$ 250\,K), where the corresponding effects involve broadening of the $\omega_2$ band accompanied by a decrease in its intensity.

\begin{figure*}
\centering
\includegraphics[width=16.0cm]{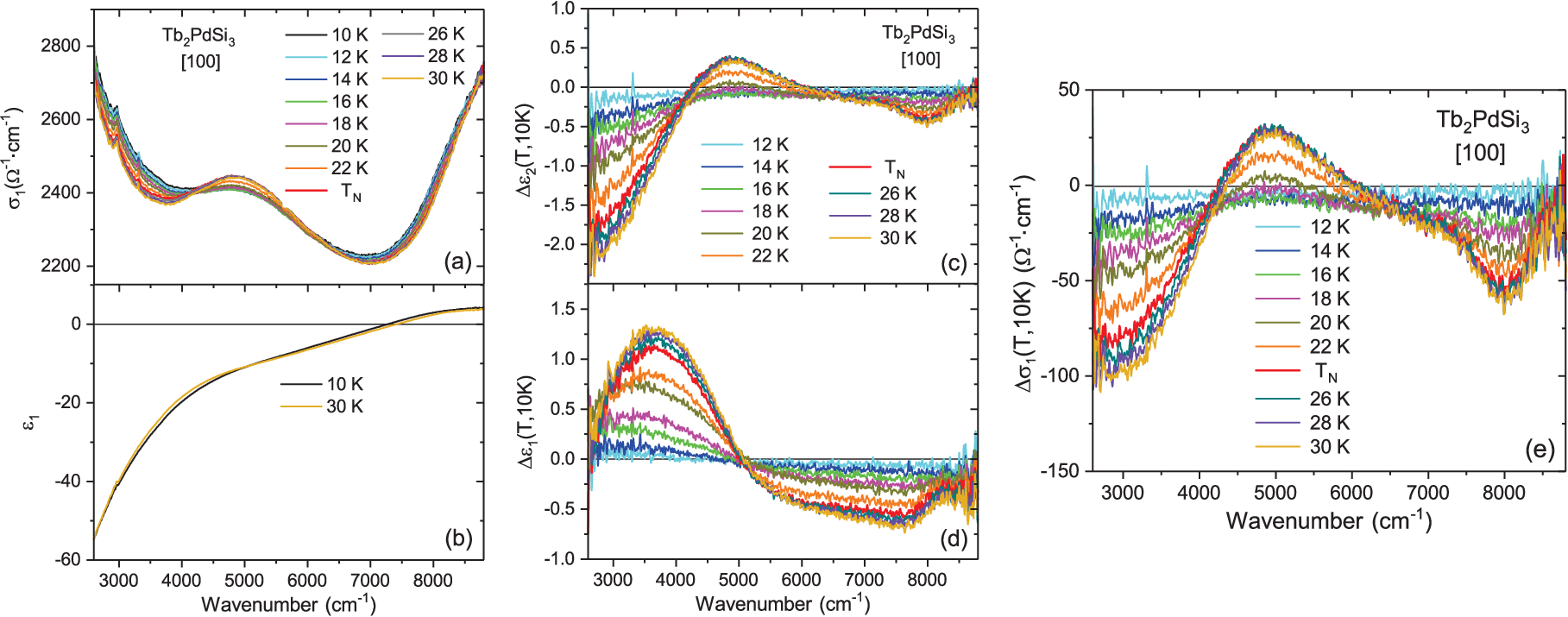}
\caption{Detailed temperature dependence of the (a) $\langle\sigma_1(\omega)\rangle$ and (b) real part of the complex dielectric function $\langle\varepsilon_1(\omega)\rangle$ for the band peaking at $\omega_2$ measured at an angle of incidence of 70$^{\circ}$ in [100] geometry across the $T_{\rm N}$\,=\,23.6\,K for the temperatures ranging from 10 to 30\,K (Sample\,2). The corresponding difference spectra (c) $\Delta\varepsilon_2$($T$,10\,K)\,=\,$\varepsilon_2(\omega,T)-\varepsilon_2(\omega,10\,{\rm K})$ and (d) $\Delta\varepsilon_1$($T$,10\,K)\,=\,$\varepsilon_1(\omega,T)-\varepsilon_1(\omega,10\,{\rm K})$ of the imaginary and real parts of the dielectric function, respectively, and (e) of the optical conductivity, $\Delta\sigma_1$($T$,10\,K)\,=\,$\sigma_1(\omega,T)-\sigma_1(\omega,10\,{\rm K})$.}
\label{Fig4}
\end{figure*}

The present results shown in Figs.\,~\ref{Fig2}(a) and \ref{Fig3}(a) reveal that the $\omega_2$ optical band is more pronounced in the [100] $\sigma_1(\omega)$ spectra of a Tb$_2$PdSi$_3$ single crystal, where it displays a prominent temperature dependence around the $T_{\rm N}$, 
however, it is evidently suppressed in the perpendicular [001] response and its temperature changes are also weak. Fig.\,~\ref{Fig4}(a-e) presents the detailed temperature dependence of the optical conductivity $\sigma_1(\omega)$ and the real part of the complex dielectric function $\varepsilon_1(\omega)$ for the $\omega_2$ optical band for the [100] axis across $T_{\rm N}$\,=\,23.6\,K. From the displayed difference spectra $\Delta\varepsilon_2$($T$,10\,K), $\Delta\varepsilon_1$($T$,10\,K), and $\Delta\sigma_1$($T$,10\,K) one can see that the crucial behavior of the $\omega_2$ optical band becomes evident near the AFM ordering temperature at the $T_{\rm N}$. This supports the assignment of the $\omega_2$ band as being associated with the magnetically-controlled polarized excitation. 

In our earlier spectroscopic ellipsometry studies of magnetic insulators it was convincingly demonstrated that magnetically-controlled optical bands associated with the HS and LS intersite $d_id_j$ electronic transitions show up and can be traced in the optical conductivity spectra measured in the FM plane and in the perpendicular direction of AFM ordered spins 
(see, for example, Refs.\,~\cite{Kovaleva_LMO_PRL,Kovaleva_LMO_PRB,Kovaleva_PRB_YTO,Kovaleva_JAC}). 
Given the presumed LS-state character of the $\omega_2$ optical band associated with the intersite $d^1_id^1_j \longrightarrow d^2_id^0_j$ excitations of Tb 5$d^1$ electrons, we assign the lower-frequency $\omega_1$ band to the HS state. The intersite HS (triplet) and LS (singlet) excitations occur in an electron pair where two electrons with parallel or antiparallel spins, respectively, are localized at the same site in the lattice. Here, the multiplet of four excited states, namely, (i) HS $^3T_1$ at energy $U - 3J_H$, (ii, iii) a pair of degenerate LS $^1T_2$ and $^1E$ excitations at $U - J_H$, and (iv) $^1A_1$ LS excitation at $U + 2J_H$ \cite{TanabeSugano}, can be described by the on-site Coulomb repulsion $U$ of the electrons with opposite spins at the same orbital and Hund's rule coupling constant $J_H$ \cite{Kovaleva_SciRep_2012}. 

The assignment of the polarized HS and LS MIR optical excitations in a Tb$_2$PdSi$_3$ crystal allowed us to estimate the effective parameters of $U^*$ and $J_{H_{eff}}$. Thus, for the [100] response, for $\omega_1$\,=\,$U^*-3J_{H_{eff}}$\,=\,1625\,cm$^{-1}$ and $\omega_2$\,=\,$U^*-J_{H_{eff}}$\,=\,5100\,cm$^{-1}$, we have $U^*$\,=\,6838\,cm$^{-1}$ (0.85\,eV) and $J_{H_{eff}}$\,=\,1738\,cm$^{-1}$ (0.22\,eV). This allows us to predict that the higher-frequency $^1A_1$ LS-state excitation $U^*+2J_{H_{eff}}$ will show up at {\mbox 10\,313}\,cm$^{-1}$, which is in good agreement with the experimentally observed optical band at $\omega_3$\,=\,{\mbox 10\,420}\,cm$^{-1}$ (see, Table\,\ref{tbl1}). Similarly, for the [001] response, for $\omega_1$\,=\,$U^*-3J_{H_{eff}}$\,=\,1883\,cm$^{-1}$ and $\omega_2$\,=\,$U^*-J_{H_{eff}}$\,=\,4485\,cm$^{-1}$, we have $U^*$\,=\,5786\,cm$^{-1}$ (0.72\,eV) and $J_{H_{eff}}$\,=\,1300\,cm$^{-1}$ (0.16\,eV). From the obtained parameters, we predict that the higher-frequency $^1A_1$ LS-state excitation $U^*+2J_{H_{eff}}$ will appear at 8390\,cm$^{-1}$ in the [001] response. The latter estimate is well consistent with the experimentally determined maximum of the optical band $\omega_3$\,=\,8037\,cm$^{-1}$ (see, Table\,\ref{tbl2}). The proximity of the $\omega_3$ optical bands to the predicted position is a genuine consistency check, which supports the assignment of the $\omega_1$, $\omega_2$, and $\omega_3$ optical bands observed in the polarized optical conductivity spectra of a Tb$_2$PdSi$_3$ single crystal.
For comparison, from a comprehensive polarized spectroscopic ellipsometry study 
of an AFM insulator LaTiO$_3$ with the $T_{\rm N}$\,=\,146\,K \cite{Kovaleva_JAC}, we were able to identify the intersite $d^1_id^1_j \rightleftharpoons d^2_id^0_j$ excitations, in particular, the LS-state excitations (ii, iii) at 3.7 and (iv) at 5.15\,eV, which, in turn, define the HS-state excitation (i) at 2.7\,eV. The estimated values of the on-site Coulomb repulsion $U$\,$\sim$\,4.2\,eV and $J_H$\,$\sim$\,0.5\,eV. Similarly, from a comprehensive polarized spectroscopic ellipsometry study of a FM insulator YTiO$_3$ with the $T_{\rm C}$\,=\,30\,K \cite{Kovaleva_PRB_YTO}, we were able to identify the intersite $d^1_id^1_j \rightleftharpoons d^2_id^0_j$ excitations, in particular, the HS-state (i) at 2.85\,eV, and the LS-state (ii, iii) at 3.95\,eV. Here, the estimated parameters of the on-site Coulomb repulsion are $U$\,$\sim$\,4.5\,eV and $J_H$\,$\sim$\,0.55\,eV. Therefore, we can conclude that the parameters of $U$ and $J_H$ in the magnetic insulators are significantly larger than the effective parameters of $U^*$ and $J_{H_{eff}}$ obtained in the framework of the $d^1_id^1_j \rightleftharpoons d^2_id^0_j$ excitations of the Tb 5d$^1$ electrons for the description of the MIR optical bands $\omega_1$, $\omega_2$, and $\omega_3$. We return to the discussion on the reason for this notable discrepancy further.

Fig.\,\ref{Fig5}(a,b) presents in detail the results of the DL dispersion analysis (Eq.\,(\ref{eq2})) of the complex dielectric function of a Tb$_2$PdSi$_3$ single crystal at 10\,K in [100] and [001] polarizations, respectively, focusing on the investigated low-frequency spectral range below {\mbox 25\,000} cm$^{-1}$. Here, the optical bands at $\omega_1$, $\omega_2$, and $\omega_3$ assigned to the HS- (triplet) and LS- (singlet) state excitations for the Tb 5d$^1$ electrons essentially contribute. Fig.\,\ref{Fig5}(c,e,g) and (d,f,h) demonstrates the optical conductivity difference spectra $\Delta\sigma_1(\omega,\Delta T)$ for the temperatures between 30, 40, 75, and 10\,K, respectively, obtained for the [100] and [001] spectra. Here, the presented $\Delta\sigma_1(\omega,\Delta T$) spectra  
are superimposed with the associated optical SW changes $\Delta SW(\omega,\omega_0,\Delta T)=\int_{\omega_0}^{\omega} \Delta \sigma_1(\omega,\Delta T){\rm d}\omega$ (where $\omega_0$\,=\,350\,cm$^{-1}$), expressed in terms of the effective number of charge carriers $\Delta N_{eff}(\omega,\omega_0,\Delta T)$\,=$\frac{2m}{\pi e^2N}\Delta SW(\omega,\omega_0,\Delta T)$ (where $N$ is the density of Tb atoms and $e$ and $m$ are the free electron charge and mass, respectively). For comparison, total $N_{eff}$ values estimated for the separate Lorentz oscillators characterized by the parameters $\omega_j$ and $S_j$ ($j$\,=\,1,2,3) in the [100] and [001] geometries $N_{eff}=\frac{2m}{\pi e^2N}SW$, where $SW=\frac{\pi}{120}S_j\omega_j^2$, are given in Tables\,\ref{tbl1} and \ref{tbl2}, respectively. 

It is remarkable that the changes displayed by the $\Delta\sigma_1(\omega)$($T$,10\,K) and $\Delta N_{eff}(\omega)$($T$,10\,K) exhibit opposite trends in the [100] and [001] 
axis (see Fig.\,\ref{Fig5}(c,e,g) and (d,f,h), respectively). Here, the primary changes in the investigated spectral range below {\mbox{25\,000}\,cm$^{-1}$ can be attributed to the cumulative evolution of the Drude contribution and that of all three $\omega_1$, $\omega_2$, and $\omega_3$ optical bands. The result is the associated $\Delta N_{eff}$(30\,K,10\,K)$=-$0.006 (being negative) below {\mbox 25\,000}\,cm$^{-1}$ in the [001] direction with rising temperature across the $T_{\rm N}$. A richer performance seems to take place in the [100] axis. For example, the $\Delta\sigma_1(\omega)$(30\,K,10\,K) spectra reveal a distinct maximum corresponding to the position of the $\omega_2$ optical band, where the appearance of minima at either the side signifies a narrowing of this band upon crossing the $T_{\rm N}$ (as it can also be seen clearly from the experimental spectra presented in Fig.\,\ref{Fig4}(a,c,e)). Similar, albeit weaker, changes in the $\Delta\sigma_1(\omega)$(30\,K,10\,K) correspond to the position of the $\omega_3$ band. However, the changes observed at low frequencies in the $\Delta\sigma_1(\omega)$(30\,K,10\,K) can be associated with the changes in the $\omega_1$ band. Consequently, the $\Delta N_{eff}$(30\,K,10\,K)$=0.006$ (being positive) is observed in the investigated spectral range below {\mbox 25\,000}\,cm$^{-1}$ in the [100] axis. Using the following equation
\begin{eqnarray}
\Delta N^{av}_{eff}=\frac{2\Delta N_{eff}^{[100]}}{3}+\frac{\Delta N_{eff}^{[001]}}{3}
\label{eq3}
\end{eqnarray}
we can estimate average $\Delta N_{eff}^{av}$(30\,K,10\,K) associated with partial SW changes $\Delta SW(\omega_c,\omega_0,\Delta T)=\int_{\omega_0}^{\omega_c} \Delta \sigma_1(\omega,\Delta T){\rm d}\omega$, where $\omega_0$\,=\,350\,cm$^{-1}$ and $\omega_c$\,=\,{\mbox 25\,000}\,cm$^{-1}$. Thus, we can estimate that the average changes in the effective number of Tb 5d$^1$ electrons constitute $\Delta N_{eff}^{av}$\,(30\,K,10\,K)=\,0.002. Then, from the relationship $K=\frac{\hbar}{a^2m}N_{eff}$ relating the kinetic energy $K$ to $N_{eff}$ (where $a$\,$\approx$\,4.1\AA\ is the in-plane unit cell parameter of Tb$_2$PdSi$_3$, 
$\hbar$ is Planck's constant, and $m$ is the free electron mass) we can obtain $\Delta K^{av}=0.44 N_{eff}^{av}$(30\,K,10\,K)\,=\,0.0009\,eV. For the total optical SW being conserved, the missing amount should be compensated in the far-infrared (FIR) range below $\omega_0$\,=\,350\,cm$^{-1}$ associated with $\Delta SW$(30\,K,10\,K)\,=\,$\int_0^{\omega_0} \Delta \sigma_1(\omega){\rm d}\omega$.
\begin{figure*}
\centering
\includegraphics[width=16.0cm]{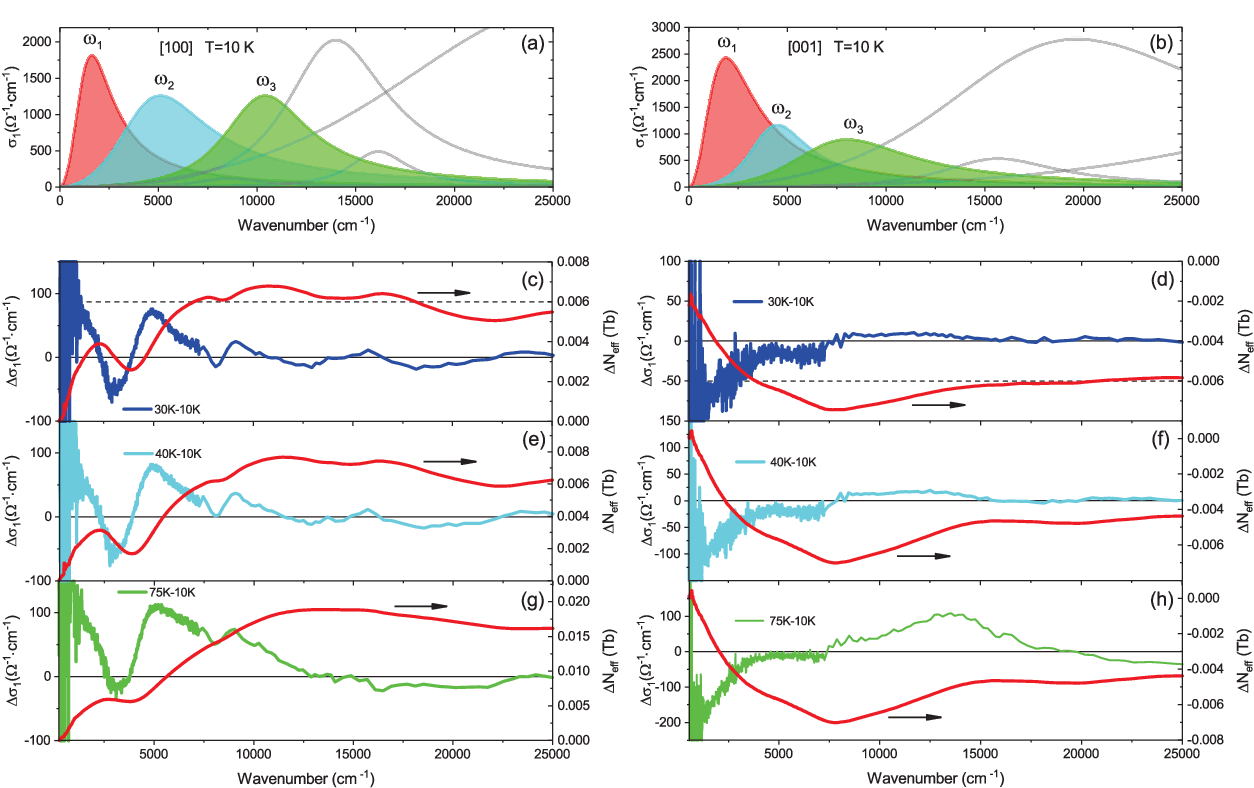}
\caption{Difference in the optical conductivity, $\Delta \sigma_1(\omega)$,  between 30 and 10\,K (solid blue curves), between 40 and 10\,K (solid cyan curves), and between 75 and 10\,K (solid green curves) in the (c,e,g) [100] and (d,f,h) [001] geometries, respectively. The associated changes in the effective number of charge carriers $\Delta N_{eff}(\omega)$ are shown by solid red curves. (a,b) Lorentz bands resulting from the classical dispersion analysis (Eq.(\ref{eq2})) of the complex dielectric function at $T$=10\,K are displayed (the low-frequency Lorentz bands represented by red, blue, and green shaded area are listed as $\omega_1$, $\omega_2$, and $\omega_3$, respectively, in Tables\,\ref{tbl1} and \ref{tbl2}.)}
\label{Fig5}     
\end{figure*}

Further we consider the results presented in Fig.\,\ref{Fig5}(e,g). As one can see, increasing temperature from 30 to 40\,K causes minor changes in the 
$\Delta N_{eff}$(40\,K,10\,K). However, increasing temperature from 30 to 75\,K leads to the essential changes in the $\Delta N_{eff}$(75\,K,10\,K) in the investigated spectral range below {\mbox 25\,000}\,cm$^{-1}$. The latter evidence is related to the temperature range where the broad peak is observed in the magnetic susceptibility of Tb$_2$PdSi$_3$ near $T^*$\,$\sim$\,55\,K \cite{Bonner}. This effect can be analyzed in the view of electronic charge carrier localization effects. Theoretical predictions of the electronic charge carrier localization (self-trapping) is associated with the so-called self-trapping energy (see Refs.\,\cite{Stoneham,Kovaleva_JETP_2002} and references therein), which is the difference between the localization and relaxation energies. The localization energy is mostly an increase in the electronic charge carrier (electron or hole) kinetic energy $K$ due to its localization at a finite place from a totally delocalized state. The relaxation energy $V$ represents an energy gain due to the polarization (or screening) of the surrounding medium caused by the localized charge. Thereby, a delicate balance between the localization and relaxation energies represented by the large terms, which often differs by a very small amount only. Obviously, the associated $\Delta N_{eff}$(10\,K,75\,K) cannot be balanced by the SW transfer to the FIR frequencies. From Fig.\,\ref{Fig5}(g,h) it follows that the SW changes attain $\Delta N_{eff}$[100]\,=\,0.016 and $\Delta N_{eff}$[001]\,=\,$-$0.004, respectively, below 25 000\,cm$^{-1}$. Thus, the average $\Delta N_{eff}^{av}$\,=\,0.0094, in accordance with Eq.\,(\ref{eq3}). This amount corresponds to the average kinetic energy $\Delta K^{av}$\,=\,0.0042\,eV. This change in the $\Delta K^{av}$ corresponds to a temperature of $\sim$50\,K, suggesting that at this temperature the electronic localization effects are essentially involved into the physics of Tb$_2$PdSi$_3$. 
Since the broad peak is observed in the magnetic susceptibility near 
$T^*$\,$\sim$\,55\,K \cite{Bonner} we suggest that it is associated with the Tb 5d$^1$ electrons localized on the hexagonal plaquettes of the Tb$_2$PdSi$_3$ crystal lattice.
  
\begin{figure*}
\centering
\includegraphics[width=16.0cm]{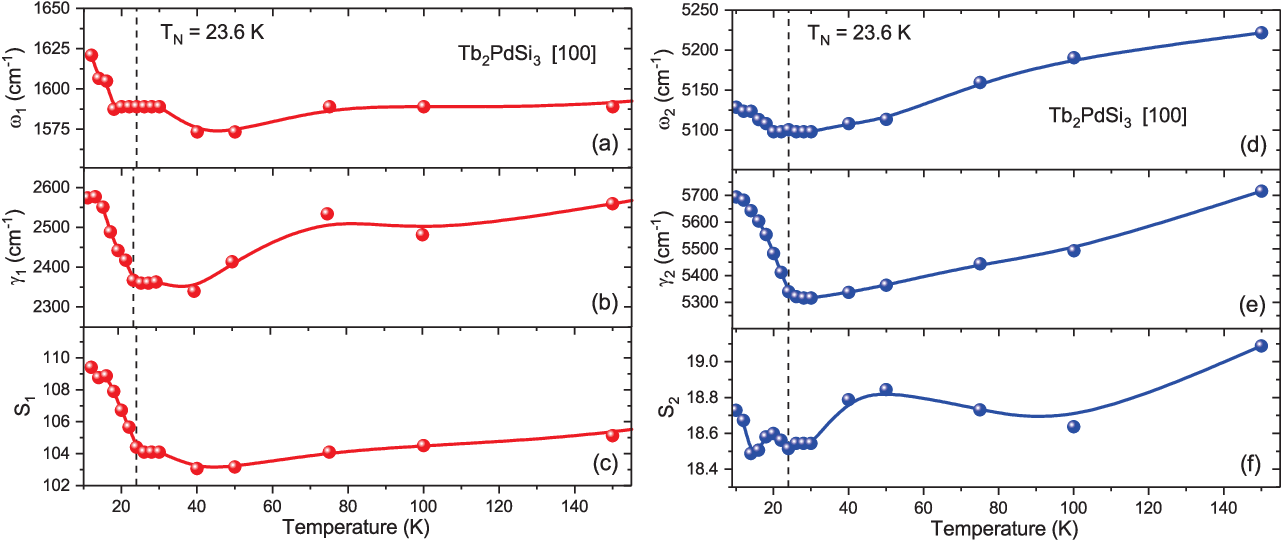}
\vspace{-4mm}
\caption{Detailed $T$ dependence around the $T_{\rm N}$\,=\,23.6\,K of the maxima positions $\omega_j$, FWHM $\gamma_j$ and oscillator strength $S_j$ for the MIR (a-c) $\omega_1$ and (d-f) $\omega_2$ optical bands, respectively, resulting from the dispersion analysis (Eq.\,(\ref{eq2})) of the complex (pseudo)dielectric function spectra of the Tb$_2$PdSi$_3$ crystal (Sample\,2) presented in Fig.\,\ref{Fig4}. Uncertainties in the determined parameters $\omega_j$, $\gamma_j$, and $S_j$ are within the symbols size.}
\label{Fig6}     
\end{figure*}

Finally, in Fig.\,\ref{Fig6}(a-c) and (d-f) we summarize the detailed $T$-dependent behavior around the $T_{\rm N}$\,=\,23.6\,K in the [100] response of the maxima positions $\omega_j$, FWHM $\gamma_j$, and oscillator strength $S_j$ of the low-frequency optical bands at $\omega_1$ and $\omega_2$, respectively, resulting from the dispersion analysis (Eq.\,(\ref{eq2})) of the complex dielectric function spectra presented in Fig.\,\ref{Fig4}(a,b). An accurate description was obtained for the $T$-dependent complex dielectric function spectra within the elaborated DL model (Eq.\,(\ref{eq2})).  
First of all, from the results of the dispersion analysis we found that the FWHM of the $\omega_1$ and $\omega_2$ optical bands show narrowing caused by the decreasing lattice anharmonicity with decreasing temperature from about 150\,K followed by the broadening below the N\'{e}el temperature $T_{\rm N}$\,=\,23.6\,K (see Fig.\,\ref{Fig6}(b,e)). Also, the peak positions of the $\omega_1$ and $\omega_2$ optical bands exhibit an identifiable blue shift, and the oscillator strength of these bands notably increases with decreasing temperature below the AFM transition temperature at $T_{\rm N}$\,=\,23.6\,K (see Figs.\,\ref{Fig6}(a,d) and (c,f), respectively). 

\section{\label{sec:level1}DISCUSSION}
An intrinsic broadening of the Mott-Hubbard (MH) exciton bandwidth is predicted in the framework of the extended Hubbard model (in the limit of strong Coulomb repulsion $U \rightarrow \infty$) in the presence of long-range AFM spin order \cite{Fisher}. Actually, the exciton migration is solely determined by the hole migration, and the limitation for the propagation of an exciton through the lattice results through the Coulomb repulsion $U$ exerting on the hole. Meantime, the electron accompanying the hole does not participate in the spin dynamics. The hole migration governed by the hole tunneling parameter $t$ was studied in the Hubbard model by applying the moments' method \cite{Brinkman,Nagaoka,Nagaoka1}. The spectral density of the $n$th moment is weighted over the sum of potential $n$ step walks on the lattice attending by the spin rearrangement of the involved electrons. Thus, the sum of allowed walks on $n$ steps are the following: (i) excitation of an electron at some lattice site generating a hole, (ii) moving the hole by exchanging with surrounding electrons maintaining their spin, and (iii) final annihilation of the excited electron (carrying its spin) with the hole in $n$ steps at some other lattice site. The exciton band shape has been studied by Doniach {\it et al.} \cite{Fisher}. It was shown that for the FM spin arrangements all walks are possible and, hence, the exciton bandwidth can be relatively narrow. By contrast, for the AFM spin arrangements the hole propagation is strongly limited and, hence, the frequency of the zone-center exciton band could notably be shifted and its width significantly broadened.

Thus, the results of the dispersion analysis for the $\omega_1$ and $\omega_2$ optical bands are presented in Fig.\,\ref{Fig6} where the experimental investigation of the $T$-dependent line shapes (their maxima positions, FWHM, and oscillator strength) serve as a key instrumental proof of the origin of these low-energy optical bands associated with the triplet and singlet Mott-Hubbard excitonic resonances in Tb$_2$PdSi$_3$. These triplet and singlet excitations are not really bound excitons, which lie below the optical gap, but they are excitonic resonances within the continuum. ``Bad metals'' possessing strong static disorder and characterized by a linear resistivity dependence with a negative temperature coefficient of resistivity (TCR) exhibit similar behavior. For example, in $\beta$-Ta the Drude contribution in the 5d$^1$ Ta electron band decreases with increasing disorder in $\beta$-Ta films due to the localization of free charge carriers. Simultaneously, optical bands, which are peculiar for systems with strong electron correlations at which the optical SW is compensated, appear in the spectral energy range $\sim$2-4\,eV \cite{Kovaleva_APL_2015,Kovaleva_APL_2017,Kovaleva_Metals,Kovaleva_Sci_Rep_2020}. 

On the one hand, the proposed assignment for the $\omega_1$ and $\omega_2$ MIR optical bands as being associated with the triplet and singlet excitonic resonances in a Kondo-lattice metal Tb$_2$PdSi$_3$ can explain why the estimated effective parameters of the on-site Coulomb repulsion $U^*$\,=\,0.7-0.9\,eV and Hund's coupling constant $J_{H_{eff}}$\,=\,0.16-0.22\,eV are strongly reduced from those in 3d$^1$ Mott-Hubbard insulators, such as LaTiO$_3$ and YTiO$_3$, where $U$\,=\,4.2-4.5\,eV and $J_H$\,=\,0.5-0.55\,eV \cite{Kovaleva_PRB_YTO,Kovaleva_JAC}. In this respect, it is remarkable to note that the levels of excitonic resonances observed in 3d$^1$ magnetic insulators LaTiO$_3$ at 1.3\,eV \cite{Kovaleva_JAC} and in YTiO$_3$ at 1.8\,eV \cite{Kovaleva_PRB_YTO} are significantly shifted to lower energies from the corresponding HS-state transitions peaking at $\sim$2.7 and 2.85\,eV, respectively. Remarkably, the observed shift is larger in LaTiO$_3$ where the optical gap is about zero and, therfore, some free charge carriers are available. The large observed shifts of the excitonic resonances in these Mott-Hubbard insulators are seemingly associated with the large relaxation energy $V$ of about 1-1.4\,eV due to the screening effects accompanying the optical excitation. Then, the position of excitonic resonances will be governed by the screened value of $U^*$\,=\,$U-V$. It is reasonable to assume that in metallic Tb$_2$PdSi$_3$ during the optical electron excitation into the associated excitonic resonance level the polarization effect $V$ of the surrounding medium or screening of the generated hole leads to the renormalization of the parameters characterizing the levels of excitonic resonances.

%On the other hand, the Tb 5d$^1$ electron, while localized within the magnetic chain becomes %simultaneously localized at one of the nodes of the hexagonal plaquette. This, in turn, %gives rise to the formation of a Jahn-Teller-type center. Within such centers, new energy %levels for the electron emerge, associated with quantum rotors. In this scenario, entangled %states may arise for electronic excitations, which are linked both to the intersite $d_i-d_j%$ transitions and to the excitations into the energy levels of the quantum rotors. A %classical example supporting this scenario is LaMnO$_3$. The energy levels of these quantum %rotors are quantized as $E_j=\alpha j^2$, according to the values $j$ of the orbital angular %momentum $j$\,=\,1/2,\,-5/2,\,7/2,\,-11/2,\,13/2, ... and $j$\,=-1/2,\,5/2,\,-7/2,\,11/2,%\,-13/2, ... , and $\alpha$ is the tunnel splitting, which is estimated from our study of %anomalous multi-order Raman scattering in LaMnO$_3$ \cite{Kovaleva_Raman_2013}. Here, the %optical bands related to the quantum rotors appear at low temperatures with the energies of %0.21,\,0.39,\,0.55,\,0.76\,eV as the side-bands to the HS intersite $d^3-d^3$ transition and %exhibit anomalous broadening below the $T_{\rm N}$=140\,K \cite{Kovaleva_JETP_2016}. Then, %the interplay between these two types of excitonic resonances can account for the relatively %low values of the parameters $U^*$ and $J_{H_{eff}}$.          

\section{\label{sec:level1}SUMMARY}
Based on the results obtained in the present optical study of a Kondo-lattice metal Tb$_2$PdSi$_3$ with $T_{\rm N}$\,=\,23.6\,K, we can conclude that the presence of optical bands at $\sim$0.2, $\sim$0.6\,eV, and $\sim$1.0\,eV indicates the localization (or self-trapping) of Tb 5d$^1$ electrons, which sets on well above the AFM transition at $\sim$50\,K, in good agreement with the temperature $T^*$ $\sim$\,55\,K where the anomalous broad peak is observed in the magnetic susceptibility \cite{Bonner}. The nanoscale inhomogeneities in the form of droplets (or fluctuons) were predicted in disordered 
metals \cite{Krivoglaz1,Krivoglaz2,Kagan}. Namely, the localization of electrons into the nanoscale clusters leads to the development of low-energy intersite $d^1d^1 \rightleftharpoons d^2d^0$ Mott-Hubbard-type excitations associated with electron correlations. This indicates that the behavior of many materials families exhibiting a non-Fermi-liquid behavior can possibly be associated with many-particle electron localization accompanied by the activation of electron correlations, as well as the global reconstruction of the Fermi surface.         

It was discovered that the optical bands at $\sim$0.2 and $\sim$0.6\,eV display anomalous broadening below the $T_{\rm N}$. An intrinsic broadening of the bandwidth is predicted for a Mott-Hubbard (MH) exciton within the extended Hubbard model, induced by AFM ordering \cite{Fisher,Brinkman,Nagaoka,Nagaoka1}. Our results give the key indication that these MIR optical bands are associated with MH-type excitonic resonances.\\

The author acknowledges Prof. Behr for making available Tb$_2$PdSi$_3$ single crystals used in the spectroscopic ellipsometry measurements. The author acknowledges Prof. Kugel for fruitful discussuions. The author also thanks Dr. Boris for the help in the MIR ellipsometry measurements.\\  

%The authors have no conflicts to disclose.\\

The data that support the findings of this study are available
within this article.

\end{document}